\documentclass[sigconf,nonacm]{acmart}

\usepackage{microtype}
\usepackage{booktabs}
\usepackage{graphicx}
\usepackage{multirow}
\usepackage{array}
\usepackage{tabularx}
\usepackage{amsmath}
\usepackage{enumitem}
\usepackage{xspace}
\usepackage{xcolor}
\usepackage{adjustbox}
\usepackage{xurl}
\usepackage[nolist]{acronym}
\usepackage{algorithm}
\usepackage{algpseudocode}

\usepackage{tikz}
\usetikzlibrary{decorations.pathreplacing}
\usetikzlibrary{arrows.meta}
\usepackage{pgfplots}
\pgfplotsset{compat=1.18}
\usepgfplotslibrary{groupplots}

\setlist[itemize]{leftmargin=1.2em,itemsep=1pt,topsep=2pt}
\setlist[enumerate]{leftmargin=1.4em,itemsep=1pt,topsep=2pt}

\newcommand{\Ser}{\operatorname{Ser}}

\newcommand{\Adv}{\operatorname{Adv}}

\def\BibTeX{{\rm B\kern-.05em{\sc i\kern-.025em b}\kern-.08em
T\kern-.1667em\lower.7ex\hbox{E}\kern-.125emX}}

\begin{document}
\begin{acronym} % \acro{}[]{{\ }}
\acro{A2A}[A2A]{{Agent-to-Agent}}
\acro{ACK}[ACK]{{Acknowledgement}}
\acro{ACT}[ACT]{{Access Control Token}}
\acro{AGM}[AGM]{{Algebraic Group Model}}
\acro{AOMDL}[AOMDL]{{Another One-More Discrete Logarithm problem}}
\acro{API}[API]{{Application Programming Interface}}
\acro{AS}[AS]{{Authorization Server}}
\acro{ARP}[ARP]{{Address Resolution Protocol}}
\acro{AWS}[AWS]{{Amazon Web Services}}
\acro{CDH}[CDH]{{Computational Diffie-Hellman}}
\acro{CLI}[CLI]{{Command Line Interface}}
\acro{CNM}[CNM]{{Container Network Model}}
\acro{CPU}[CPU]{{Central Process Unit}}
\acro{CSA}[CSA]{{Cloud Security Alliance}}
\acro{CVE}[CVE]{{Common Vulnerabilities and Exposures}}
\acro{DAC}[DAC]{{Discretionary Access Control}}
\acro{DAG}[DAG]{{Directed Acyclic Graph}}
\acro{DDH}[DDH]{{Decisional Diffie–Hellman}}
\acro{DDoS}[DDoS]{{Distributed Denial of Service}}
\acro{DL}[DL]{{Discrete Logarithm}}
\acro{DLP}[DLP]{{Discrete Logarithm Problem}}
\acro{DNS}[DNS]{{Domain Name System}}
\acro{DoS}[DoS]{{Denial of Service}}
\acro{DSS}[DSS]{{Digital Signature Standard}}
\acro{ECC}[ECC]{{Elliptic Curve Cryptography}}
\acro{ECDSA}[ECDSA]{{Elliptic Curve Digital Sign Algorithm}}
\acro{EdDSA}[EdDSA]{{Edwards-curve Digital Signature Algorithm}}
\acro{ENISA}[ENISA]{{European Network and Information Security Agency}}
\acro{EUF-CMA}[EUF-CMA]{{Existential Unforgeability under Chosen-Message Attack}}
\acro{FAPESC}[FAPESC]{Funda\c{c}\~{a}o de Amparo \`{a} Pesquisa e Inova\c{c}\~{a}o do Estado de Santa Catarina}
\acro{FDH}[FDH]{{Full-Domain-Hash}}
\acro{FH}[FH]{{Fukumitsu-Hasegawa}}
\acro{FN-DSA}[FN-DSA]{{Fast Fourier Transform over NTRU-Lattice-Based Digital Signature Algorithm}}
\acro{gRPC}[gRPC]{{gRPC Remote Procedure Calls}}
\acro{HDD}[HDD]{{Hard Disk Drive}}
\acro{HMAC}[HMAC]{{Hash-based Message Authentication Code}}
\acro{HTTP}[HTTP]{{Hypertext Transfer Protocol}}
\acro{IaaS}[IaaS]{{Infrastructure-as-a-Service}}
\acro{IAM}[IAM]{{Identity and Access Management}}
\acro{IBS}[IBS]{{Identity-Based Signature}}
\acro{IEEE}[IEEE]{{Institute of Electrical and Electronics Engineers}}
\acro{IDS}[IDS]{{Intrusion Detection System}}
\acro{ICMP}[ICMP]{{Internet Control Message Protocol}}
\acro{IPC}[IPC]{{Interprocess Communication}}
\acro{IPS}[IPS]{{Intrusion Prevention System}}
\acro{IoT}[IoT]{{Internet of Things}}
\acro{IDP}[IdP]{{Identity Provider}}
\acro{IETF}[IETF]{{Internet Engineering Task Force}}
\acro{IP}[IP]{{Internet Protocol}}
\acro{IRI}[IRI]{{Internationalized Resource Identifiers}}
\acro{JCS}[JCS]{{JSON Canonicalization Scheme}}
\acro{JOSE}[JOSE]{{JSON Object Signing and Encryption}}
\acro{JSON}[JSON]{{JavaScript Object Notation}}
\acro{JSON-LD}[JSON-LD]{{JavaScript Object Notation for Linked Data}}
\acro{JWK}[JWK]{{JSON Web Key}}
\acro{JWS}[JWS]{{JSON Web Signature}}
\acro{JWP}[JWP]{{JSON Web Proof}}
\acro{JWT}[JWT]{{JSON Web Token}}
\acro{PACTOld}[PACT]{{Prefix-Authenticated Chain Tokens}}
\acro{PACT}[PACT]{{Privacy-preserving Authorization for Cooperative agenTs}}
\acro{JWT-LD}[JWT-LD]{{JSON Web Token for Linked Data}}
\acro{KVM}[KVM]{{Kernel-based Virtual Machine}}
\acro{KGC}[KGC]{{Key Generation Center}}
\acro{LABP2D}[LabP2D]{Labotat\'{o}rio de Processamento Paralelo e Distribu\'{i}do}
\acro{LLM}[LLM]{{Large Language Model}}
\acro{LM-OTS}[LM-OTS]{{Leighton-Micali One-Time Signatures}}
\acro{LMS}[LMS]{{Leighton--Micali Signatures}}
\acro{LSVID}[LSVID]{{Lightweight SPIFFE Verifiable Identity Document}}
\acro{LTS}[LTS]{{Long Term Support}}
\acro{LXC}[LXC]{{Linux Containers}}
\acro{LXD}[LXD]{{Linux Container Hypervisor}}
\acro{MAC}[MAC]{{Message Authentication Code}}
\acro{MCP}[MCP]{{Model Context Protocol}}
\acro{MDP}[MDP]{{Merkle Disclosure Proof}}
\acro{MITM}[MitM]{{Man-in-the-Middle}}
\acro{ML-DSA}[ML-DSA]{{Module-Lattice-Based Digital Signature Algorithm}}
\acro{mTLS}[mTLS]{{Mutual Transport Layer Security}}
\acro{MV}[MV]{{m\'{a}quina virtual}}
\acrodefplural{MV}[MVs]{{m\'{a}quinas virtuais}}
\acro{NAT}[NAT]{{Network Address Translation}}
\acro{NIC}[NIC]{{Network Interface Controller}}
\acro{NIST}[NIST]{{National Institute of Standards and Technology}}
\acro{NVD}[NVD]{{National Vulnerability Database}}
\acro{OCI}[OCI]{{Open Container Initiative}}
\acro{ODA}[ODA]{{OAuth Delegated Authorization}}
\acro{OMDL}[OMDL]{{One-More Discrete Logarithm problem}}
\acro{OS}[OS]{{operating system}}
\acro{EPA}[EPA]{{Extensible Post-Quantum Authorization}}
\acro{OTS}[OTS]{{One-Time Signature}}
\acro{PaaS}[PaaS]{{Platform-as-a-Service}}
\acro{PKI}[PKI]{Public Key Infrastructure}
\acro{PoC}[PoC]{Proof of Concept}
\acro{PoP}[PoP]{Proof of Possession}
\acro{PSS}[PSS]{Probabilistic Signature Scheme}
\acro{PPT}[PPT]{Probabilistic Polynomial-Time}
\acro{PRM}[PRM]{Protected Resource Metadata}
\acro{QPT}[QPT]{Quantum Polynomial-Time}
\acro{RAM}[RAM]{{Random Access Memory}}
\acro{RBAC}[RBAC]{{Role Based Access Control}}
\acro{RDF}[RDF]{{Resource Description Framework}}
\acro{ROM}[ROM]{{Random Oracle Model}}
\acro{REST}[REST]{{Representational State Transfer}}
\acro{RL}[RL]{{Revocation List}}
\acro{SaaS}[SaaS]{{Software-as-a-Service}}
\acro{SAS}[SAS]{{Sequential Aggregation Signature}}
\acro{SchoCo}[SchoCo]{{Schnorr Concatenation}}
\acro{SD-JWT}[SD-JWT]{{Selective Disclosure JWT}}
\acro{SDN}[SDN]{{Software Defined Networks}}
\acro{SELinux}[SELinux]{{Security-Enhanced Linux}}
\acro{SLA}[SLA]{{Service Level Agreement}}
\acro{SMACK}[SMACK]{{Simple Mandatory Access Control Kernel}}
\acro{SPIFFE}[SPIFFE]{{Secure Production Identity Framework For Everyone}}
\acro{STP}[STP]{{Spanning Tree Protocol}}
\acro{SLH-DSA}[SLH-DSA]{{Stateless Hash-based Digital Signature Algorithm}}
\acro{SVID}[SVID]{{SPIFFE Verifiable Identity Document}}
\acro{TCP}[TCP]{{Transmission Control Protocol}}
\acro{TTP}[TTP]{{Trusted Third Party}}
\acro{URI}[URI]{{Uniform Resource Identifier}}
\acro{vEth}[vEth]{{Virtual Ethernet}}
\acro{VLAN}[VLAN]{{Virtual LAN}}
\acro{VM}[VM]{{virtual machine}} 
\acro{VMM}[VMM]{{Virtual Machine Manager}}
\acro{VNI}[VNI]{{Virtual Network Interface}}
\acro{VPN}[VPN]{{Virtual Private Network}}
\acro{VXLAN}[VXLAN]{{Virtual Extensible LAN}}
\acro{VTEP}[VTEP]{{VXLAN Tunnel Endpoint}}
\acro{WIMSE}[WIMSE]{{Workload Identity in Multi System Environment}}
\acro{ZKP}[ZKP]{{Zero Knowledge Proof}}

\end{acronym}%listofacronyms}

% Explicit definitions keep manuscript acronyms available with acronym[nolist],
% even if the external acronym list uses local \acro entries.

% Anonymous research submission; production metadata are intentionally omitted.
\setcopyright{none}
\settopmatter{printacmref=false}
\acmConference{}{}{}
\acmDOI{}
\acmISBN{}

% \ccsdesc[500]{Security and privacy~Access control}
\title{EPA: Extensible Post-Quantum Authorization}

\author{Marco A. Marques}
\email{m.a.marques@rug.nl}
\affiliation{%
  \institution{University of Groningen}
  \city{Groningen}
  \country{The Netherlands}
}
\affiliation{%
  \institution{Universidade de São Paulo}
  \city{São Paulo}
  \country{Brazil}
}

\author{Marcos A. Simplicio Jr.}
\email{mjunior@larc.usp.br}
\affiliation{%
  \institution{Universidade de São Paulo}
  \city{São Paulo}
  \country{Brazil}
}

\author{Fatih Turkmen}
\email{f.turkmen@rug.nl}
\affiliation{%
  \institution{University of Groningen}
  \city{Groningen}
  \country{The Netherlands}
}

\begin{abstract}
Multi-agent workflows require agents to transfer restricted authority while preserving verifiable authorization across successive handoffs.
In post-quantum settings, signatures and public keys can substantially increase the evidence accumulated by extensible authorization tokens.
This paper presents Extensible Post-Quantum Authorization (EPA), a construction that separates reusable request authentication from hash-based one-time signatures for authorization extensions.
Each holder can provision multiple continuation keys, each used once to authenticate a successor authorization bound to recipient-generated keys.
Protected services can verify the complete authorization lineage offline, without contacting the issuer or preceding agents.
We analyze continuation authenticity under explicit cryptographic and key-custody assumptions and integrate EPA into five existing Agent-to-Agent (A2A) applications.
The evaluation compares four Leighton--Micali one-time signature (LM-OTS) profiles with reusable FN-DSA-512 and ML-DSA-65 continuation signatures in cryptographic benchmarks, and evaluates two of these profiles against the same baselines and post-quantum authorization-server reissuance (PQ-AS) in A2A workflows, including a two-hop topology.
At eight extensions, LM-OTS N24/W8 and N32/W8 produce public tokens 79.8\% and 71.8\% smaller than ML-DSA-65, respectively, under the evaluated inline-key representation.
PQ-AS achieves lower mean workflow latency in all five applications with a locally available authorization server.
EPA instead carries cryptographic evidence of successive authorization transfers within the token, whereas PQ-AS requires separate records to reconstruct earlier transfers.
\end{abstract}

\maketitle

\pagestyle{plain}
\thispagestyle{plain}

\section{Introduction}

Multi-agent applications distribute work among specialized agents that interact with protected tools and services.
Assigning a task to another agent, however, does not establish which operations the recipient is authorized to perform.
To enforce least privilege, delegated authorizations should restrict recipients to the permissions required for their tasks, while protected services must verify and enforce these restrictions \cite{south-authenticated-delegation:2025}.

In a post-quantum migration, protecting agent identities and communication channels is insufficient if authorization evidence still relies on quantum-vulnerable signatures.
Recent NSA and UK NCSC guidance emphasizes migration urgency and cryptographic agility~\cite{nsa-pqc-transition:2026,ncsc-pqc-urgency:2026}.
Evidence costs are particularly relevant to extensible tokens: FN-DSA-512 signatures and public keys occupy 666 and 897 bytes, while ML-DSA-65 uses 3,309 and 1,952 bytes~\cite{rfc9958:2026}, compared with 64 and 32 bytes for Ed25519.

An \ac{AS} can reissue restricted tokens, as in OAuth 2.0 Token Exchange~\cite{rfc8693:2020}, but each reissuance requires server contact and reconstructing past transfers may require additional records.
Extensible tokens instead let holders derive restricted authorizations locally and carry authenticated evidence of successive extensions for public verification~\cite{biscuit:2026,oauth-delegated-authorization:2026,ucan:2026}.
This distinction matters in \ac{A2A} workflows, whose task coordination protocol does not specify how transferred authority is restricted or how successive extensions are authenticated~\cite{a2a-specification:2026}.
 
 AI-NativeBench provides executable multi-agent applications with \ac{A2A} coordination and \ac{MCP} integration~\cite{ai-nativebench:2026,mcp-spec:2026}.
We use these applications to investigate authorization in existing agent workflows.
For example, in SQLAssistant, an orchestrator assigns SQL generation to a specialized agent, to which our integration grants restricted access to a protected database service.
The agent can authenticate multiple requests, whereas transferring authority to another agent requires authenticating a successor.

A straightforward post-quantum migration of existing extensible authorization mechanisms replaces classical signatures with post-quantum counterparts while retaining their underlying key and signature structure. Such an approach fails to exploit the asymmetry between authorization use and extension: while exercising an authorization requires reusable signing keys, each individual extension can be authenticated using a dedicated one-time signing key. Exploiting this asymmetry offers an opportunity to reduce accumulated cryptographic evidence without sacrificing independent key custody or public verifiability.

Building on these observations, we introduce \ac{EPA}, which separates reusable request authentication from independent hash-based one-time signing keys for authorization extensions.
Recipients retain their private keys, while protected services verify the accumulated authorization lineage offline and enforce inherited restrictions.
We evaluate a construction of \ac{EPA} in five AI-NativeBench applications, comparing \ac{LM-OTS} continuation profiles with reusable FN-DSA-512 and ML-DSA-65 signatures and post-quantum \ac{AS}-mediated reissuance (PQ-AS).
At eight extensions, \ac{LM-OTS} N24/W8 produces public tokens 79.8\% smaller than ML-DSA-65 under the evaluated inline-key representation.
We also examine verification and workflow costs, including multi-hop authorization.

The paper makes the following contributions:

\begin{itemize}
    \item A post-quantum hash-based extensible authorization construction that separates reusable request authentication from one-time authorization extensions, with a security analysis.

    \item An integration with the \ac{A2A} protocol that supports restricted delegation with independent key custody and offline verification of the authorization chain.

    \item An experimental comparison of post-quantum authorization mechanisms, examining token sizes, cryptographic costs, and workflow performance across five agent applications and multi-hop authorization.
\end{itemize}

\section{Background and Design Requirements}
\label{sec:background}

This section introduces the \ac{A2A} protocol used for agent communication and the hash-based signatures used by \ac{EPA} to authenticate authorization extensions.
It then defines the requirements for secure authorization transfers.

\subsection{A2A Protocol and Authorization}
\label{sec:background-a2a}

The \ac{A2A} protocol is an open standard for communication between AI agents, following a client-server model in which one agent requests work from another~\cite{a2a-specification:2026}.
Agents advertise their capabilities, endpoints, and authentication requirements through Agent Cards.
An agent may respond directly with a \texttt{Message} or create a \texttt{Task} identified by a server-generated \texttt{taskId}.
Tasks support progress updates and may request additional input or authentication.

\ac{A2A} supports established authentication mechanisms, including OAuth 2.0, and requires servers to enforce access controls.
When additional authentication is needed, a task can enter the \texttt{AUTH\_REQUIRED} state.
However, the protocol does not define how restricted authorizations are derived or cryptographically authenticated across successive transfers.
Its extension mechanism allows applications to exchange authorization-related information without modifying the core protocol.
Agents may also access protected tools through \ac{MCP}, where authorization for the requested operations must be verified separately from the \ac{A2A} interaction.

\subsection{Leighton-Micali One-Time Signatures}
\label{sec:background-ots}

Hash-based signatures provide a post-quantum alternative to lattice-based schemes, relying on cryptographic hash functions rather than lattice assumptions.
One-time variants require each private key to be used at most once, since reuse can compromise security.
In \ac{LM-OTS}, specified in RFC~8554~\cite{rfc8554}, the private key contains secret values that initialize independent hash chains.
To sign a message, its hash and a checksum determine how many times each secret is hashed.
The verifier applies the remaining hash computations to the signature values and compares the reconstructed public key with the expected one.
A signature can be verified repeatedly without violating the one-time signing restriction.

\ac{LM-OTS} is parameterized by the hash output length \(n\), in bytes, and the Winternitz parameter \(w\), which determines how many bits of the message digest and checksum are represented by each chain.
Larger values of \(w\) produce smaller signatures but require more hash computations.
RFC~8554 specifies parameter sets with 256-bit hash outputs (\(n=32\)), while RFC~9858~\cite{rfc9858} introduces shorter 192-bit variants (\(n=24\)).
The shorter output reduces public-key and signature sizes, at the cost of a smaller cryptographic security margin.
This work evaluates N24/W4, N24/W8, N32/W4, and N32/W8, with the two N24 variants also integrated into the \ac{A2A} applications.
\ac{LMS} uses Merkle trees to authenticate multiple \ac{LM-OTS} public keys, while HSS extends this approach through a hierarchy of such trees~\cite{rfc8554}.
In contrast, \ac{EPA} uses standalone \ac{LM-OTS}, with each continuation public key authenticated directly.

\subsection{Design Requirements}

Transferring restricted authority between agents requires authenticating successive authorizations, protecting recipients' private keys, and allowing services to verify the complete authorization history.
For extensible tokens, these properties must hold without requiring the issuer to participate in each transfer.
We identify five requirements:

\begin{itemize}
    \item \textbf{R1---Post-quantum authenticity.} Protect issued authorizations and their authenticated extensions against forgery by quantum-capable adversaries.

    \item \textbf{R2---Local extension.} Allow agents to derive restricted authorizations locally without requiring renewed issuance by the authorization server.

    \item \textbf{R3---Public verification.} Verify the complete authorization chain using public cryptographic evidence and a trusted authorization root, without contacting the issuer or preceding holders.

    \item \textbf{R4---Independent key custody.} Allow each holder to generate and retain the private keys used to exercise or extend its authorization without sharing them with preceding holders.

    \item \textbf{R5---Compact authorization evidence.} Limit the accumulation of cryptographic evidence across successive authorization extensions under a specified post-quantum profile, while satisfying requirements R3 and R4.
\end{itemize}

These requirements involve cryptographic construction, key management, and the underlying authorization mechanism, which determines admissible restrictions and whether a request is permitted.

\section{Related Work}
\label{sec:related-work}

Existing authorization mechanisms differ in how authority is transferred, how extensions are authenticated, and what evidence is required to verify the authorization history.
These differences become particularly relevant under post-quantum cryptography, where accumulated signatures and public keys can substantially increase token size.
Table~\ref{tab:related-mechanisms} compares the documented properties of existing mechanisms (R1--R4) and illustrates their potential per-extension cryptographic costs under selected post-quantum signatures (R5).

\begin{table*}[t]
\centering
\caption{Selected authorization mechanisms: support for R1--R4 and indicative per-extension cryptographic evidence size (R5).}
\label{tab:related-mechanisms}
\footnotesize
\setlength{\tabcolsep}{3pt}
\renewcommand{\arraystretch}{1.05}
\begin{tabularx}{\textwidth}{@{}Xlccccr@{}}
\toprule
\textbf{Mechanism} & \textbf{Cryptographic profile}
& \textbf{R1} & \textbf{R2} & \textbf{R3} & \textbf{R4}
& \textbf{R5 (B/ext.)} \\
\midrule
Macaroons
& HMAC-SHA256 & Y & Y & N & N & N/A \\
SPKI/SDSI
& RSA/DSA & N & Y & Y$^*$ & Y & $\approx 1{,}563\text{--}5{,}261^\dagger$ \\
WAVE
& Ed25519 & N & Y & Y & Y & $\approx 2{,}229\text{--}8{,}570^\dagger$ \\
Lineage (UMA 2.0)
& HMAC-SHA256 & Y & N & N & N/A & N/A \\
Biscuit
& Ed25519/ECDSA & N & Y & Y & N & N/A \\
UCAN
& Ed25519/ECDSA & N & Y & Y & Y & $\approx 1{,}563\text{--}5{,}261^\dagger$ \\
OAuth Token Exchange (PQ-AS)
& ML-DSA-65 & Y & N & N & Y & N/A \\
OAuth Delegated Authorization
& Asymmetric (policy-selected) & -- & Y & Y & Y & $\approx 1{,}563\text{--}5{,}261^\dagger$ \\
Attenuating Authorization Tokens
& Ed25519 required & N & Y & Y & Y & $\approx 1{,}563\text{--}5{,}261^\dagger$ \\
WIMSE with delegator binding
& Ed25519, ML-DSA optional & Opt. & Y & Y & Y & $\approx 1{,}563\text{--}5{,}261^\dagger$ \\
\midrule
EPA (N24)
& ML-DSA-65 + LM-OTS N24 (W8/W4) & Y & Y & Y & Y & $700/1{,}300$ \\
EPA (N32)
& ML-DSA-65 + LM-OTS N32 (W8/W4) & Y & Y & Y & Y & $1{,}180/2{,}236$ \\
\bottomrule
\end{tabularx}

\vspace{3pt}
\begin{minipage}{\textwidth}
\footnotesize
Y and N indicate support and lack of support; Opt. denotes optional post-quantum support, and -- an unspecified profile.
R1--R4 concern the stated profiles.
R2 excludes \ac{AS} reissuance and resource-server-assisted delegation; R3 requires public verification of the root and transitions ($^*$ SPKI/SDSI additionally requires a trusted resource ACL).
R4 concerns independent key custody: PQ-AS supports recipient-held request keys but not local extension, while R4 is inapplicable to Lineage.

R5 applies only when R3 and R4 hold and counts signature and inline public-key bytes per extension, excluding encoding and protocol overhead.
The $\dagger$ ranges project hypothetical FN-DSA-512 to ML-DSA-65 migrations of linear chains (two signatures for WAVE), without implying implementation or equivalent security.
\ac{EPA} values assume one continuation key per state and use \ac{LM-OTS} signature and public-key sizes for W8/W4.
Each additional provisioned key adds 48 bytes for N24 or 56 bytes for N32 and requires independent single-use custody.
ML-DSA-65 authenticates roots and requests.
Measured token growth in Section~\ref{sec:evaluation-size} adds 65 bytes per extension.
\ac{EPA} authenticity remains conditional on Section~\ref{sec:security}; N/A in R5 indicates that R3 or R4 is unmet.
\end{minipage}
\end{table*}

\subsection{Extensible and Verifiable Authorization Chains}
\label{sec:related-authorization}

Extensible authorization mechanisms differ in how holders restrict authority, how extensions are verified, and who controls the signing keys.
Macaroons use chained MACs to authenticate additional caveats, enabling efficient attenuation without public-key signatures~\cite{macaroons:2014}.
However, verification requires secret key material rather than public evidence, and holders extend a macaroon using its existing MAC value.

Public-key approaches allow authorization evidence to be verified without shared secrets.
SPKI/SDSI uses signed authorization certificates evaluated against a resource's trusted access-control list~\cite{spki-sdsi:2001}.
WAVE organizes restrictive attestations into a decentralized authorization graph, assembling verifiable proofs through storage and discovery infrastructure~\cite{wave:2019}.
UCAN represents successive delegations as signed capability grants that can be assembled into a verifiable proof chain~\cite{ucan:2026}.
These mechanisms support independently controlled keys but do not define complete post-quantum signing profiles.

Biscuit also supports public verification, but accumulates restrictions within a single token rather than assembling separate delegation grants.
Holders append Datalog blocks authenticated by a chain of publicly verifiable signatures~\cite{biscuit:2026}.
An unsealed token carries the private key required for its next extension, which may remain known to a preceding holder.
Biscuit currently specifies classical signature algorithms rather than a post-quantum profile.

\subsection{Authorization in Agent Workflows}

Agent workflows must distinguish assigned tasks from the authority required to execute them.
South et al.~\cite{south-authenticated-delegation:2025} emphasize that delegation should rely on authenticated grants rather than agent instructions.
CapChain~\cite{capchain:2026} applies capability restrictions to application-state updates and tracks information provenance, while CapAgent~\cite{capagent:2026} uses derivable credentials to constrain API operations and arguments through \ac{MCP}.
AIP~\cite{aip:2026} connects agent identity and delegation across A2A and \ac{MCP}, including a Biscuit-based mode that carries the key for the next extension.

OAuth 2.0 Token Exchange~\cite{rfc8693:2020} allows an \ac{AS} to issue a restricted token for delegated work, including nested \texttt{act} claims that identify preceding actors.
Such claims do not provide independent cryptographic evidence of each transfer, and each reissuance requires the AS.
A service can verify an AS-signed token offline, but reconstructing previous transfers may require additional records.
Lineage~\cite{lineage-uma:2026} instead uses delegation records authenticated with an HMAC secret held by the resource server.
It supports restricted multi-hop delegation but requires resource-server participation and does not provide public chain verification.

Several recent Internet-Drafts allow holders to derive restricted authorizations without contacting the issuer.
OAuth Delegated Authorization~\cite{oauth-delegated-authorization:2026} links signed successor tokens through the public key bound to the preceding token, while recipients retain their private keys.
Attenuating Authorization Tokens~\cite{attenuating-agent-tokens:2026} also support local extension with restrictions on tools, arguments, validity, and delegation depth.
Both specify offline verification of the full authorization chain.
OAuth Delegated Authorization leaves signature algorithms to verifier policy, while Attenuating Authorization Tokens require Ed25519 and permit additional algorithms.

The WIMSE Agent Delegation Chain draft~\cite{wimse-agent-delegation:2026} defines offline verification of linked authorizations and accumulated restrictions.
Its delegator-binding extension~\cite{wimse-delegator-bound:2026} additionally requires each successor to be signed using the key bound to its preceding holder.
Without this extension, verifying the chain does not necessarily establish that each transfer was authenticated by the preceding holder.
The WIMSE profile permits ML-DSA, although post-quantum signatures are optional.
Unlike the authorization-server approach, these proposals can provide public evidence of successive holder-authenticated transfers.

The mechanisms also differ in how a successor identifies its predecessor.
OAuth Delegated Authorization checks key continuity and the restrictions of the presented chain, while Attenuating Authorization Tokens and WIMSE include commitments to specific parent tokens.
None of these proposals requires one-time continuation keys distinct from reusable request-authentication keys.

\subsection{Evidence Reduction and One-Time Delegation}
\label{sec:related-ots}

The accumulation of post-quantum signatures and public keys has motivated approaches to reducing authorization evidence.
The Biscuit project's migration analysis identifies signed-block size as a practical concern~\cite{biscuit-pq:2026}.
LaBRADOR demonstrates aggregation of Falcon signatures, reducing transmitted signature evidence through a different cryptographic construction~\cite{labrador:2024}.
The PQ-Agentic Delegation draft instead allows intermediate grants to be represented by references, with missing evidence retrieved or cached by the verifier~\cite{pquip-pq-agentic-delegation:2026}.
These approaches introduce different computation or evidence-availability requirements.

\ac{EPA} retains the authorization history in the token and uses independently provisioned one-time keys to authenticate extensions.
Earlier work on one-time proxy signatures and bounded delegation established related forms of restricted signing authority~\cite{wang-pieprzyk-ots-proxy:2003,nishide-one-time-delegation:2020,krenn-single-use:2021}.
\ac{EPA} applies one-time signing to successive authorization extensions, with each state identifying the keys authorized to authenticate its successors.
This preserves self-contained public chain verification but requires a separate key for every potential extension and reliable enforcement of the one-time signing restriction.

\section{EPA Construction}
\label{sec:EPA}

\ac{EPA} enables local extension of issuer-signed authorizations while preserving post-quantum authentication of the accumulated evidence.
The issuer signs the root using a post-quantum signature scheme, each holder uses a reusable post-quantum key to authenticate requests, and independently provisioned \ac{LM-OTS} keys authenticate authorization extensions.
Each continuation key may authenticate at most one successor; multiple successors require distinct keys provisioned before the current state is signed.
The intended holder generates the request and continuation key pairs, supplies their public keys for inclusion in the state, and retains the private keys.

\subsection{States and Authorization Evidence}
\label{sec:EPA-objects}

Let $D_i$ denote the authorization data of state $i$, representing either a complete authorization or restrictions interpreted together with preceding states.
Each state binds the holder's reusable request public key, from $(sk_i^{\mathrm{use}},pk_i^{\mathrm{use}})$, and the continuation public keys authorized to authenticate its successors.
A thumbprint computed with $H_{\mathrm{key}}$ over the canonical public-key encoding binds the request key to the state; the algorithms denote this computation by $\mathsf{Thumb}$.
The state is
\[
S_i=(D_i,j_i,K_i),\qquad j_i=H_{\mathrm{key}}(pk_i^{\mathrm{use}}),
\]
where
\[
K_i=(pk_{i,0}^{\mathrm{cont}},\ldots,pk_{i,k_i-1}^{\mathrm{cont}})
\]
is a canonically ordered sequence of $k_i$ distinct \ac{LM-OTS} continuation public keys; $K_i=()$ denotes a terminal state.

The issuer holds a post-quantum signing key pair $(sk_{\mathrm{AS}},pk_{\mathrm{AS}})$ under $\Sigma_{\mathrm{AS}}$, and the verifier trusts $pk_{\mathrm{AS}}$.
The root is $R=(\mathsf{profile},S_0)$, where $\mathsf{profile}$ specifies the cryptographic algorithms and encodings.
Each extension adds a successor state $S_i$, a signature $\sigma_i$, and an index $c_i$ selecting its verification key from the preceding state.
After $d$ extensions, the authorization lineage is
\[
\mathcal L_d=(R,\sigma_R,(c_1,S_1,\sigma_1),\ldots,(c_d,S_d,\sigma_d)).
\]
Here, $\sigma_R$ is the issuer's signature, and $\sigma_i$ is verified under $K_{i-1}[c_i]$, with $0\leq c_i<k_{i-1}$.

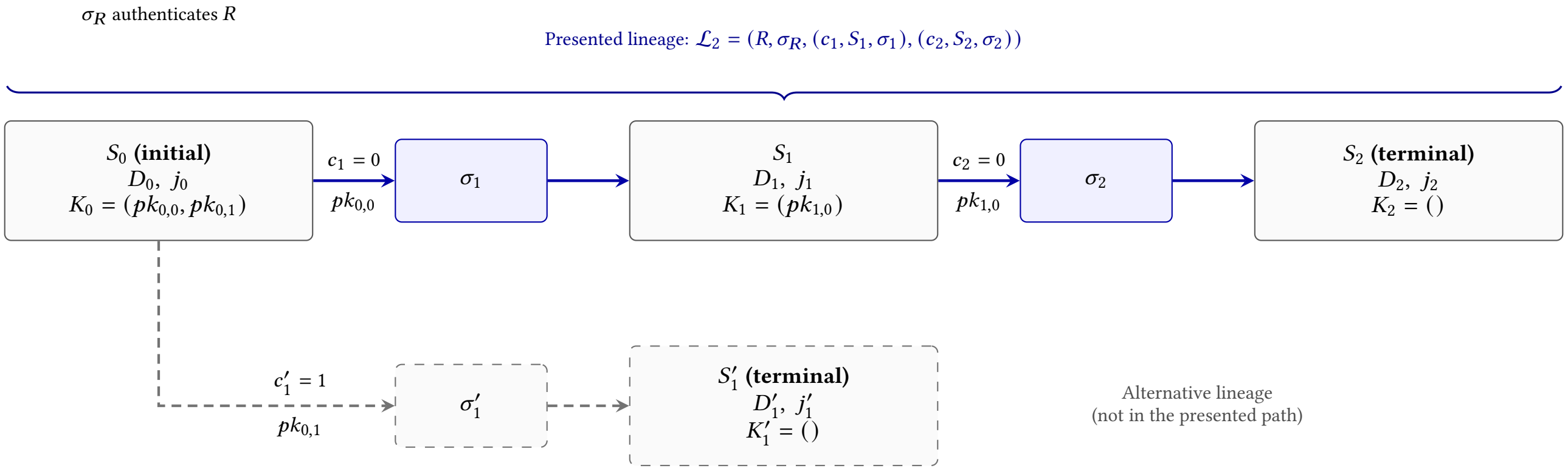
\begin{figure*}[htb!]
    \centering
    % Arrows into signature boxes identify the predecessor's
% verification key and its selector. Arrows out identify
% the successor state authenticated by that signature.
\begin{tikzpicture}[
    >=stealth,
    font=\footnotesize,
    state/.style={
        draw=black!65,
        fill=black!2,
        rounded corners=2pt,
        align=center,
        minimum width=3.35cm,
        minimum height=1.30cm,
        inner sep=5pt
    },
    sig/.style={
        draw=blue!65!black,
        fill=blue!6,
        rounded corners=2pt,
        align=center,
        minimum width=1.65cm,
        minimum height=0.90cm,
        inner sep=3pt
    },
    path/.style={
        ->,
        line width=0.85pt,
        draw=blue!65!black
    },
    branch/.style={
        ->,
        densely dashed,
        line width=0.80pt,
        draw=black!55
    }
]

% Presented authorization
\node[state] (s0) at (0,0)
    {\textbf{$S_0$ (initial)}\\
     $D_0,\ j_0$\\
     $K_0=(pk_{0,0},pk_{0,1})$};

\node[sig] (sig1) at (3.40,0)
    {$\sigma_1$};

\node[state] (s1) at (6.80,0)
    {\textbf{$S_1$}\\
     $D_1,\ j_1$\\
     $K_1=(pk_{1,0})$};

\node[sig] (sig2) at (10.20,0)
    {$\sigma_2$};

\node[state] (s2) at (13.60,0)
    {\textbf{$S_2$ (terminal)}\\
     $D_2,\ j_2$\\
     $K_2=()$};

% Alternative successor
\node[sig,dashed,draw=black!55,fill=black!2]
    (sigb) at (3.40,-2.45)
    {$\sigma'_1$};

\node[state,dashed,draw=black!55]
    (sb) at (6.80,-2.45)
    {\textbf{$S'_1$ (terminal)}\\
     $D'_1,\ j'_1$\\
     $K'_1=()$};

% Main path: selectors and verification keys
\draw[path]
    (s0.east) --
    node[above,font=\scriptsize] {$c_1=0$}
    node[below,font=\scriptsize] {$pk_{0,0}$}
    (sig1.west);

\draw[path] (sig1.east) -- (s1.west);

\draw[path]
    (s1.east) --
    node[above,font=\scriptsize] {$c_2=0$}
    node[below,font=\scriptsize] {$pk_{1,0}$}
    (sig2.west);

\draw[path] (sig2.east) -- (s2.west);

% Alternative path
\draw[branch]
    (s0.south) |-
    node[above,pos=0.80,font=\scriptsize] {$c'_1=1$}
    node[below,pos=0.80,font=\scriptsize] {$pk_{0,1}$}
    (sigb.west);

\draw[branch] (sigb.east) -- (sb.west);

% Root authentication
\node[font=\scriptsize,align=center] at (0,1.80)
    {$\sigma_R$ authenticates $R$};

% Alternative path annotation
\node[font=\scriptsize,align=center,text=black!70]
    at (11.30,-2.45)
    {Alternative lineage\\
     (not in the presented path)};

% Presented lineage
\draw[
    blue!55!black,
    decorate,
    decoration={brace,amplitude=4pt,mirror},
    line width=0.6pt
]
    (-1.65,1.03) -- (15.26,1.03)
    node[midway,above=8pt,font=\scriptsize]
    {Presented lineage:
    $\mathcal L_2=(R,\sigma_R,
    (c_1,S_1,\sigma_1),
    (c_2,S_2,\sigma_2))$};

\end{tikzpicture}
    \Description{The issuer signs root state S0, containing authorization data D0, request-key binding j0, and two continuation public keys. One root continuation key authenticates S1, whose continuation key authenticates terminal S2. The other root continuation key authenticates a separate successor S1-prime. Each public continuation key points to the signature verified under it; the presented chain includes only S0, S1, and S2.}
    \caption{An \ac{EPA} authorization with two successive extensions and a separate successor of the root.
    The presented lineage retains each included state's complete continuation-key set without carrying signatures for other successors.}
    \label{fig:EPA-design-overview}
\end{figure*}

Figure~\ref{fig:EPA-design-overview} illustrates two possible successors of the root state $S_0$.
Separate continuation keys authenticate $S_1$ and $S_1'$, while a key in $S_1$ authenticates the extension to $S_2$.
Although $S_2$ has no continuation keys, its holder can still authenticate requests using the key bound by $j_2$.
The presented lineage for $S_2$ contains only the selected path and its signatures, but retains both public continuation keys in $S_0$.
Token size therefore depends on the depth of the presented lineage and the number of keys provisioned at each included state.

\subsection{Authenticating Extensions}
\label{sec:EPA-representation}

\ac{EPA} authenticates each successor in the context of the preceding authorization history using a rolling hash commitment.
Let $P_p$ uniquely identify the selected algorithms and encoding rules, and let $\Ser$ be an injective, length-delimited encoding.
Each state is encoded as
\[
b_i=\Ser(D_i,j_i,\mathsf{Concat}(K_i)),
\]
where $\mathsf{Concat}(K_i)$ encodes the complete canonical key sequence, with unambiguous key boundaries and cardinality under the selected profile.
The signed messages and lineage commitments are
\[
\begin{aligned}
m_R &=\Ser(\mathsf{RootTag}_2,P_p,b_0),\\
\ell_0&=H_{\mathrm{lin}}\!\left(\Ser(\mathsf{RootCommitTag}_2,pk_{\mathrm{AS}},P_p,b_0)\right),\\
m_i&=\Ser(\mathsf{ContinueTag}_2,P_p,\ell_{i-1},\mathsf{Byte}(c_i),b_i),\\
\ell_i&=H_{\mathrm{lin}}(m_i),\qquad i\geq1.
\end{aligned}
\]
The function Byte encodes the selected key index as an unsigned byte, with at most 64 continuation keys per state.
Distinct domain tags separate root issuance, root commitment, and continuation.
Each $\ell_i$ binds the states and selected key indices, but excludes signature bytes.
This binding relies on collision resistance of $H_{\mathrm{lin}}$ and injectivity of $\Ser$ (Section~\ref{sec:security-lineage-binding}).

The evaluated \ac{EPA} construction uses ML-DSA-65 for root issuance and request authentication, SHA-384 for $H_{\mathrm{lin}}$, and SHA-256 for request-key thumbprints.
Continuation signatures use standalone \ac{LM-OTS} with the SHA-256/192 parameter sets N24/W4 and N24/W8~\cite{rfc8554,rfc9858}.
Their signatures occupy 1,252 and 652 bytes, respectively; W8 trades additional hash computations for smaller signatures.
Each continuation key uses an independently sampled 16-byte identifier $I$ and $q=0$.

Canonical encoding is required for all authenticated fields.
The checks $\mathsf{ValidUseKey}$, $\mathsf{ValidThumb}$, and $\mathsf{ValidKeySet}$ cover request keys, thumbprint encodings, and continuation-key formats, cardinality, order, and distinctness, respectively.
Key canonicalization rejects invalid or duplicate entries rather than silently discarding them.
Verification rejects malformed objects, noncanonical encodings, and unsupported profiles; these checks do not establish exclusive private-key custody or prevent a key from being referenced in multiple states.

\subsection{Construction and Verification}
\label{sec:EPA-algorithms}

The \ac{AS} validates the cryptographic profile and holder-supplied public keys before signing $m_R$, producing $\mathcal L_0=(R,\sigma_R)$.
To create a successor, the holder starts from a verified lineage and the commitment reconstructed during that verification.
In agent transfers, the recipient's public keys are authenticated by the handoff protocol before inclusion in the successor state.
The surrounding authorization mechanism determines which successor authorizations are admissible; signing a successor does not, by itself, enforce attenuation.
Algorithm~\ref{alg:EPA-extend} defines the cryptographic operation, including $\mathsf{BeginOnce}$, which reserves the selected continuation key before signing.

\begin{algorithm}[htb!]
\scriptsize
\caption{$\mathsf{Extend}$}
\label{alg:EPA-extend}
\begin{algorithmic}[1]
\Require Verified lineage $\mathcal L_i$ under trusted $pk_{\mathrm{AS}}$, with $\ell_i$ derived from that verification
\Require Index $s$ and unused private key $sk$ corresponding to $K_i[s]$
\Require Successor $D_{i+1}$, $pk_{i+1}^{\mathrm{use}}$, and $K_{i+1}$
\State Extract $(\mathsf{profile},S_0)$, derive $P_p$, and obtain tip $S_i=(D_i,j_i,K_i)$
\If{$s\notin\{0,\ldots,|K_i|-1\}$ or $sk$ is not bound to $K_i[s]$}
    \State \Return $\bot$
\EndIf
\If{$\neg\mathsf{ValidUseKey}(\mathsf{profile},pk_{i+1}^{\mathrm{use}})$}
    \State \Return $\bot$
\EndIf
\State $K_{i+1}\gets\mathsf{CanonicalizeKeys}(\mathsf{profile},K_{i+1})$
\If{$K_{i+1}=\bot$ or $\neg\mathsf{ValidKeySet}(\mathsf{profile},K_{i+1})$}
    \State \Return $\bot$
\EndIf
\State $j_{i+1}\gets\mathsf{Thumb}(pk_{i+1}^{\mathrm{use}})$
\State $S_{i+1}\gets(D_{i+1},j_{i+1},K_{i+1})$
\State $b_{i+1}\gets\Ser(D_{i+1},j_{i+1},\mathsf{Concat}(K_{i+1}))$
\State $m_{i+1}\gets\Ser(\mathsf{ContinueTag}_2,P_p,\ell_i,\mathsf{Byte}(s),b_{i+1})$
\If{$\neg\mathsf{BeginOnce}(sk)$}
    \State \Return $\bot$
\EndIf
\State $\sigma_{i+1}\gets\mathsf{LMOTS.Sign}(sk,m_{i+1})$
\If{signing fails}
    \State \Return $\bot$ \Comment{capability remains consumed}
\EndIf
\State \Return $\mathcal L_i\,\|\,(s,S_{i+1},\sigma_{i+1})$
\end{algorithmic}
\end{algorithm}

In the evaluated \ac{A2A} integration, recipient and task bindings are checked before signing to avoid consuming keys for invalid handoffs.
Algorithm~1 describes the cryptographic extension, while the runtime durably retains the signed authorization before delivery.
Section~4.4 discusses the custody and recovery requirements of BeginOnce.

\begin{algorithm}[htb!]
\scriptsize
\caption{$\mathsf{VerifyLineage}$}
\label{alg:EPA-verify-lineage}
\begin{algorithmic}[1]
\Require Trusted issuer key $pk_{\mathrm{AS}}$; chain $\mathcal L_d$
\State Parse $\mathcal L_d=(R,\sigma_R,(c_1,S_1,\sigma_1),\ldots,(c_d,S_d,\sigma_d))$
\State Parse $R=(\mathsf{profile},S_0)$
\If{the chain is malformed or noncanonical, or $\mathsf{profile}$ is not permitted}
    \State \Return $(\mathsf{false},\bot)$
\EndIf
\State Derive $P_p$ from $\mathsf{profile}$
\State Parse $S_0=(D_0,j_0,K_0)$; encode $b_0$ canonically
\If{$\neg\mathsf{ValidThumb}(\mathsf{profile},j_0)$ or $\neg\mathsf{ValidKeySet}(\mathsf{profile},K_0)$}
    \State \Return $(\mathsf{false},\bot)$
\EndIf
\State $m_R\gets\Ser(\mathsf{RootTag}_2,P_p,b_0)$
\If{$\neg\Sigma_{\mathrm{AS}}.\mathsf{Verify}(pk_{\mathrm{AS}},m_R,\sigma_R)$}
    \State \Return $(\mathsf{false},\bot)$
\EndIf
\State $\ell_0\gets H_{\mathrm{lin}}(\Ser(\mathsf{RootCommitTag}_2,pk_{\mathrm{AS}},P_p,b_0))$
\For{$i=1,\ldots,d$}
    \If{$c_i\notin\{0,\ldots,|K_{i-1}|-1\}$}
        \State \Return $(\mathsf{false},\bot)$
    \EndIf
    \State Parse $S_i=(D_i,j_i,K_i)$; encode $b_i$ canonically
    \If{$\neg\mathsf{ValidThumb}(\mathsf{profile},j_i)$ or $\neg\mathsf{ValidKeySet}(\mathsf{profile},K_i)$}
        \State \Return $(\mathsf{false},\bot)$
    \EndIf
    \If{$\sigma_i$ is malformed or incompatible with $\mathsf{profile}$}
        \State \Return $(\mathsf{false},\bot)$
    \EndIf
    \State $m_i\gets\Ser(\mathsf{ContinueTag}_2,P_p,\ell_{i-1},\mathsf{Byte}(c_i),b_i)$
    \If{$\neg\mathsf{LMOTS.Verify}(K_{i-1}[c_i],m_i,\sigma_i)$}
        \State \Return $(\mathsf{false},\bot)$
    \EndIf
    \State $\ell_i\gets H_{\mathrm{lin}}(m_i)$
\EndFor
\State $V_d\gets(pk_{\mathrm{AS}},\mathsf{profile},(S_0,\ldots,S_d),\ell_d)$
\State \Return $(\mathsf{true},V_d)$
\end{algorithmic}
\end{algorithm}

On success, $\mathsf{VerifyLineage}$ returns $V_d$, containing the authenticated states, profile, trusted issuer key, and final lineage commitment.
This establishes the authenticity of the authorization history, not whether its permissions authorize a particular request.
The surrounding authorization mechanism interprets the authenticated $D_i$ values and determines whether the resulting authority permits a request.
In the evaluated implementation, $D_0$ contains a Biscuit authority block and successors contain appended policy blocks.
Biscuit evaluates their permissions and restrictions cumulatively under its trust-scope rules~\cite{biscuit:2026}, while \ac{EPA} authenticates the blocks and their order.

To exercise $S_d$, the holder presents its request public key $pk_d^{\mathrm{use}}$ and a signature
\[
P_d=\Sigma_{\mathrm{use}}.\mathsf{Sign}
\bigl(sk_d^{\mathrm{use}},
\Ser(\mathsf{UseTag},\ell_d,a,o,r,n)\bigr),
\]
where $a$, $o$, $r$, and $n$ denote the audience, operation, resource binding, and nonce.
The encoding is unambiguous and domain-separated from issuance and continuation.
The verifier checks $\mathsf{Thumb}(pk_d^{\mathrm{use}})=j_d$, verifies $P_d$, and enforces authorization and freshness against the reconstructed request context.

\subsection{One-Time Key Lifecycle}
\label{sec:EPA-lifecycle}

The security of \ac{LM-OTS} requires a continuation private key to be used at most once, including across concurrent attempts and failures.
$\mathsf{BeginOnce}$ represents a signing gate that durably records consumption before signing, subject to the custody system's concurrency and failure assumptions.
The evaluated runtime retains completed authorizations for recovery and retransmission without signing again.
If signing or retention fails after reservation, the key remains unavailable, although another unused key may authenticate a successor.
Task-based recovery also requires retaining the signed authorization and its authenticated assignment binding.
Public verification cannot establish global key non-reuse or exactly-once workflow execution (Section~\ref{sec:security-reuse}).

\section{A2A Integration}
\label{sec:architecture}

\begin{figure*}[!t]
\centering
\includegraphics[width=\textwidth]{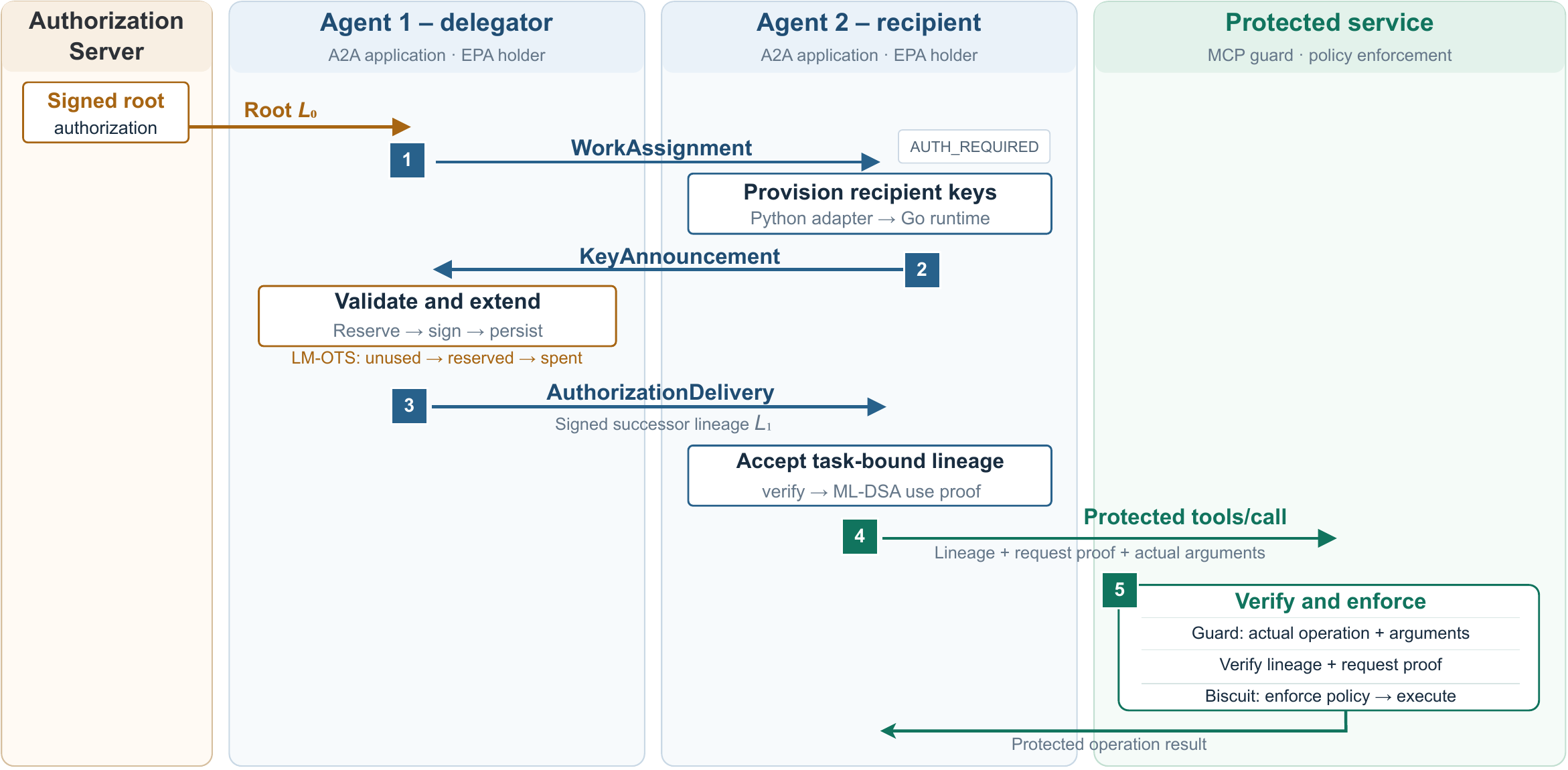}
\caption{Authorization transfer and protected operation execution in an \ac{A2A} workflow.
The handoff establishes a restricted authorization bound to the recipient's keys, while the protected service independently verifies the resulting authorization and request proof.}
\Description{Sequence diagram with four participants: an authorization server, a delegating agent, a recipient agent, and a protected service.
The authorization server issues a signed root authorization to the delegator.
The delegator sends a work assignment, and the recipient responds with newly provisioned public keys.
The delegator validates and extends the authorization using a one-time continuation key, recording its consumption.
The recipient verifies the resulting authorization lineage and submits it with a request proof and operation arguments to the protected service.
The service verifies the lineage and request proof, enforces authorization policy, and returns the operation result.}
\label{fig:EPA-a2a-flow}
\end{figure*}

The \ac{A2A} protocol supports task coordination and authorization requests but does not prescribe how agents derive and transfer restricted authorizations~\cite{a2a-specification:2026}.
To integrate \ac{EPA}, the delegator and recipient perform an authenticated handoff in which the recipient generates and retains its own private keys.
The handoff uses three application-level objects, \texttt{WorkAssignment}, \texttt{KeyAnnouncement}, and \texttt{AuthorizationDelivery}, exchanged through three \ac{A2A} messages (Figure~\ref{fig:EPA-a2a-flow}).
These objects belong to the proposed integration rather than the core \ac{A2A} specification.

The delegator initiates the handoff with \texttt{WorkAssignment}, an authenticated request identifying the recipient, operation, and applicable restrictions.
The recipient creates an \ac{A2A} task and uses the \texttt{AUTH\_REQUIRED} state to indicate that authorization is pending.
It generates separate request-authentication and continuation key pairs, retains their private keys, and returns a \texttt{KeyAnnouncement} containing the public keys.
The announcement is signed with the recipient's operational identity key and bound to the assignment and task identifiers.
The delegator verifies the recipient's identity and checks the announced keys against the authenticated assignment, operation, and predecessor authorization.
Announcements exceeding the permitted continuation-key capacity are rejected before signing.

After validating the announcement, the delegator derives a restricted successor authorization bound to the recipient's public keys.
It signs the extension with an unused continuation key and delivers the resulting token in an \texttt{AuthorizationDelivery} message associated with the task.
The recipient verifies the authorization history, confirms that the token binds its announced keys, and checks that the authorization is consistent with the assignment before accepting it.

The same handoff supports successive authorization transfers.
An agent that receives an authorization with unused continuation keys may subsequently act as a delegator, extending its authority to another agent.
For example, in the evaluated SQLAssistant two-hop topology, the SQL Generation agent receives authorization from the orchestrator and subsequently extends it to the Compliance Checker.
In the corresponding star topology, the orchestrator authorizes the Compliance Checker directly.

The integration authenticates \ac{A2A} participants through configured credentials, while signed key announcements bind recipients to their authorization keys.
Operational identity keys are distinct from request and continuation keys (Section~\ref{sec:implementation}), and their signatures are not included in the public \ac{EPA} token.
Consequently, protected services can verify the authorization history and request authentication without independently verifying the recipient's \ac{A2A} identity.
For interactions without persistent tasks, an authenticated assignment identifier provides the corresponding binding.

To access a protected \ac{MCP} operation, the recipient presents its authorization and a request-specific proof generated with its reusable request key.
The service verifies the authorization history and request proof, then evaluates the authenticated permissions and restrictions against the requested operation, its arguments, and trusted context.
Execution proceeds only when these checks succeed, without contacting the issuer or preceding agents.

Delivery failures do not require reusing a consumed continuation key.
A retained authorization can be retransmitted with its authenticated assignment binding.
If the authorization cannot be recovered and no unused continuation key remains, the agent must obtain another valid authorization to complete the handoff.

\section{Security Analysis}
\label{sec:security}

The analysis concerns the authenticity of the issuer-signed root and successive authorization states against a quantum polynomial-time adversary.
The guarantee rests on post-quantum signatures, the lineage commitment, and one-time key custody.

\subsection{Adversarial Model}
\label{sec:security-model}

The adversary may construct, modify, and replay authorization lineages, generate its own keys, and request signatures on chosen authorization data.
The issuer's private key remains secret, and verifiers trust its public key.
A protected continuation instance is an independently generated standalone \ac{LM-OTS} key pair with a uniformly sampled 128-bit identifier $I$ and fixed index $q=0$.
Its private key remains with its legitimate holder and may be used for at most one signing attempt over its lifetime, even if the public key appears in multiple states.
Before signing, the honest interface verifies the predecessor lineage, identifies the selected key and its custodian, and reconstructs the predecessor commitment from verified evidence.
Protected continuation keys remain secret throughout the experiment, and adaptive compromise after provisioning is excluded.
Keys controlled by adversarial participants are modeled as auxiliary keys and are not protected instances.

An authenticity violation occurs when a verifier accepts a root never signed by the issuer or a transition not authenticated by the selected protected continuation key for that transition.
This includes changes to authenticated permissions, keys, or other state fields, and the insertion of new states.
A signature produced by an honest interface counts as authenticated regardless of delivery. An alternative valid signature for the same authenticated transition is not a new violation.

\subsection{Lineage-Commitment Binding}
\label{sec:security-lineage-binding}

Each continuation signature authenticates the successor state relative to the preceding authorization history.
The rolling commitment $\ell_i$ binds a signature-free prefix comprising the root, selected continuation-key indices, and successive states; the signatures are carried and verified separately.
The root commitment includes the trusted issuer key, profile, and initial state, while each continuation commitment includes its predecessor commitment, selected key index, and successor state.

\noindent\textbf{Lemma (prefix binding).}
If two distinct authorization prefixes produce the same lineage commitment, a collision in $H_{\mathrm{lin}}$ exists.
Indeed, distinct final hash inputs with equal outputs give a collision; equal inputs identify the same state and key index and reduce the question to their predecessor commitments.
Recursive application reaches either a collision or identical prefixes.
The proof appears in Appendix~\ref{app:security-proof}.
\vspace{-0.2cm}
\subsection{Continuation Authenticity}
\label{sec:security-target}

Assume post-quantum EUF-CMA security of the issuer signature scheme, post-quantum collision resistance of $H_{\mathrm{lin}}$, and canonical, injective serialization.
For continuation, assume multi-instance one-time EUF-CMA security of standalone \ac{LM-OTS} against quantum polynomial-time adversaries with classical chosen-message signing queries, including in the presence of adversarially generated auxiliary keys.
Let $N$ bound the number of protected continuation instances across all states and branches, including unused keys.
The primitive assumption is conditioned on distinct identifiers among protected instances; independent 128-bit identifiers collide with probability at most $N(N-1)/2^{129}$.

\noindent\textbf{Proposition (conditional continuation authenticity).}
Under these assumptions, including the exclusion of adaptive compromise of protected keys and lifetime-wide single-use enforcement, the continuation-authenticity advantage satisfies
\[
\begin{aligned}
\Adv^{\mathsf{cont}}_{\mathrm{EPA}}(\mathcal A)\leq{}&
\Adv^{\mathsf{pq\mbox{-}euf\mbox{-}cma}}_{\Sigma_{\mathrm{AS}}}(\mathcal B_R)\\
&+\Adv^{\mathsf{pq\mbox{-}mu\mbox{-}1euf\mbox{-}cma}}_{\mathrm{LMOTS}}(\mathcal B_C;N)\\
&+\Adv^{\mathsf{pq\mbox{-}coll}}_{H_{\mathrm{lin}}}(\mathcal B_H)
+\frac{N(N-1)}{2^{129}}.
\end{aligned}
\]
The computational costs of the reductions are included in the corresponding primitive advantages.

\noindent\emph{Proof sketch.}
The reductions examine the adversary's final lineage and the verified predecessors submitted to signing interfaces, identifying the first unauthenticated root or protected transition.
An unsigned root yields an issuer-signature forgery.
An unauthenticated transition under a protected key either verifies a message never signed under that key, yielding a one-time signature forgery, or reuses a signed message in a different contextual transition, yielding a collision in $H_{\mathrm{lin}}$ by prefix binding.
References to the same protected key share one lifetime signing allowance.
Appendix~\ref{app:security-proof} details the experiment and reductions.

\subsection{Primitive Security and Guarantee Scope}
\label{sec:security-primitives}

The continuation-authenticity proposition assumes multi-instance post-quantum one-time unforgeability of standalone \ac{LM-OTS}.
RFC~9858 specifies the evaluated SHA-256/192 parameter sets for HSS/LMS, with generic preimage-search costs of approximately $2^{192}$ classical hash computations or $2^{96}$ sequential quantum hash evaluations, compared with $2^{256}$ and $2^{128}$ for the original 256-bit parameters~\cite{rfc9858}.
These estimates do not establish multi-instance security for standalone continuation keys.

Eaton analyzes LMS in the quantum random-oracle model~\cite{eaton17}, while Guo et al.~\cite{guo2026lms} study its security in the classical ideal-cipher model.
Strenzke~\cite{strenzke2026hourglass} presents a classical multi-target second-preimage attack on SHA-256/192 message hashing, with an estimated cost of $2^{153}$ compression calls given $2^{64}$ signatures.
The attack combines signatures from multiple keys, making multi-instance security relevant, although its specific applicability to \ac{EPA}'s canonical continuation messages has not been established.

Generic quantum multi-target search can reduce the cost of finding a preimage among several targets, potentially introducing a security loss as the number of exposed keys grows.
However, the corresponding degradation for independently identified, domain-separated standalone LM-OTS instances is not established by these generic estimates.
The multi-instance assumption therefore covers an aggregate attack surface whose concrete quantum security remains unquantified.
This limitation is particularly relevant to N24, which offers smaller signatures at a reduced generic security margin.
The evaluated N32 profiles provide a larger-hash alternative, retaining substantial token-size savings over ML-DSA-65 under the tested representation.

The proposition therefore relies on an explicit post-quantum multi-instance assumption rather than assigning the standalone N24 profiles a NIST security category.
It establishes authenticity of the root and protected transitions, while the authorization engine, authenticated \ac{A2A} handoffs, and request proofs respectively enforce permissions, associate recipients with keys, and authenticate authorization use (Sections~\ref{sec:architecture} and~\ref{sec:security-use}).

\subsection{Request Binding and Recipient Attribution}
\label{sec:security-use}

The lineage authenticates authorization states, while the policy engine enforces their accumulated restrictions.
To authenticate a request, the service checks the presented public key against $j_d$ and verifies the ML-DSA-65 proof bound to $\ell_d$, audience, operation, nonce, and a resource digest reconstructed from the actual request arguments.
Request binding relies on post-quantum signature unforgeability, collision resistance of $H_{\mathrm{lin}}$, and second-preimage resistance of $H_{\mathrm{key}}$ and the SHA-256 digest of canonical operation data.
Collision resistance of either hash is required when an adversary can choose both corresponding inputs.
The evaluated service rejects repeated client-generated nonces through a persistent replay journal, but does not bound the age of requests presented for the first time.

Recipient identity is authenticated separately through \ac{A2A} handoffs and task bindings, not by the public lineage.
Assuming recipients retain their private keys, predecessors cannot authenticate requests or extensions as successors, but may continue exercising their own earlier authorizations.

\subsection{One-Time Use and Remaining Limits}
\label{sec:security-reuse}

One-time security requires consistent key custody across concurrent attempts, failures, and restarts.
The implementation durably reserves each continuation key before signing and retains completed authorizations for recovery or retransmission.
A failed attempt after reservation consumes the key, while another unused key may still authenticate a successor.
This provides single-use enforcement within the trusted custody system but does not protect against malicious rollback, secret cloning, or compromise of the signing component.

Public verification establishes the authenticity of the presented transitions, but cannot establish global key non-reuse, revocation, exclusive transfer, or exactly-once execution.
These properties require additional mechanisms, as does service-side freshness enforcement to prevent request replay.
The evaluated runtime clears transient \ac{LM-OTS} signing material after use but retains encrypted key seeds in persistent storage, guarded by durable consumption records.
Compromise of both the stored seeds and their encryption key could therefore enable forgery of alternative successors under previously consumed keys.
Removing consumed seeds would reduce this exposure, but protection against earlier snapshots and malicious rollback requires additional custody guarantees.

\section{Implementation}
\label{sec:implementation}

The implementation combines a Go-based \ac{EPA} runtime with Python adapters for existing \ac{A2A} agents and \ac{MCP} tools.
It separates cryptographic operations, key custody, protocol integration, and authorization enforcement.
The proposed post-quantum construction uses \ac{LM-OTS} continuation keys, while the modular runtime also supports reusable-signature baselines for controlled comparison.
A separate baseline implements post-quantum authorization-server reissuance (PQ-AS).

\subsection{Authorization Mechanisms and Baselines}

\ac{EPA} retains Biscuit's Datalog policy representation and authorization engine, replacing its native signature chain with the construction in Section~\ref{sec:EPA}.
After cryptographic verification, authenticated states are decoded into Biscuit blocks, preserving their order and accumulated symbol table.
The root contains the authority block, while subsequent blocks are evaluated according to Biscuit's trust-scope rules.

The evaluated \ac{EPA} implementation uses ML-DSA-65 for root issuance and reusable request authentication, SHA-384 for lineage commitments, and SHA-256 for request-key thumbprints.
Continuation signatures use standalone \ac{LM-OTS}, with N24/W4 and N24/W8 integrated into the \ac{A2A} applications and N32/W4 and N32/W8 evaluated in the cryptographic benchmarks.
For comparison, the runtime also supports reusable FN-DSA-512 and ML-DSA-65 continuation signatures.
These baselines retain the authorization representation and signed-message structure but replace the one-time primitive with independently generated, state-specific reusable keys.
They do not require one-time key consumption and are not instances of the proposed \ac{EPA} construction.

The PQ-AS baseline implements a subset of OAuth 2.0 Token Exchange~\cite{rfc8693:2020}.
A dedicated AS validates the parent authorization and requested restrictions before issuing an ML-DSA-65-signed JWT~\cite{rfc9964:2026} bound to a recipient key registered during experimental setup.
The sender obtains this token through an authenticated HTTP exchange and includes it in the A2A task, without the three-message EPA handoff.
PQ-AS uses Python adapters with an in-process Go cryptographic library, local key files, and SQLite replay journals, rather than EPA's subprocess runtime and encrypted custody stores.
Protected HTTP and local operations use ML-DSA-65 DPoP-style proofs~\cite{rfc9449:2023}, with request-body binding and replay protection.
Authorization checks evaluate JWT permissions and configured application policies rather than Biscuit Datalog.

\subsection{Key Custody and Runtime}

Recipients generate and retain their request-authentication and continuation private keys, providing authenticated public keys to delegators.
A holder may reuse its own request key where successive authorization states bind that key, whereas each \ac{LM-OTS} continuation key is reserved for a single signing attempt.

The Go runtime maintains encrypted, role-specific key stores and a persistent SQLite signing journal.
SQLite uses immediate write transactions, WAL mode, and synchronous=FULL; each \ac{LM-OTS} key is atomically marked consumed before signing.
Completed authorizations are retained under stable attempt identifiers for recovery without re-signing.

Python adapters maintain a separate journal for task assignments and authorization delivery.
Signing decisions are recorded before invoking Go, allowing interrupted operations to recover retained artifacts by key and attempt identifier.
Uncertain attempts remain unavailable, and no atomic transaction across the two journals is assumed.
Tests cover concurrent signing, lost responses, duplicate delivery, and selected process failures.

\subsection{A2A and MCP Integration}

The integration uses Python \ac{A2A} SDK 0.3.10 and preserves existing agent interactions.
For \ac{EPA} and the reusable-signature baselines, configured HMAC-SHA256 credentials authenticate \ac{A2A} messages and their task associations.
Recipient key announcements are separately signed with ML-DSA-65 operational identity keys and verified against trusted recipient identities.
Neither authentication mechanism contributes evidence to the public authorization lineage.

At protected \ac{MCP} operations, guards verify the lineage and request proof before evaluating restrictions against the intercepted operation, arguments, and trusted context.
The proof binds the lineage commitment, audience, operation, nonce, and a SHA-256 digest of canonical operation data, which the guard reconstructs from actual arguments and resource identifiers.
Corresponding checks protect designated database interfaces and application outputs.

The authorization layer covers SQLAssistant, BookWriter, RecruitmentAssistant, LandingPageGenerator, and SocialMediaManager from AI-NativeBench~\cite{ai-nativebench:2026}.
The integrations preserve agent roles and operations, with shared authorization components and application-specific policies.
The experimental topologies and deterministic inference replay are described in Section~\ref{sec:evaluation-setup}.

\section{Evaluation}
\label{sec:evaluation}

The evaluation examines the costs of post-quantum authorization extension in cryptographic operations, accumulated public evidence, and agent workflows.
Isolated measurements compare \ac{EPA} with reusable-signature baselines, while application experiments compare holder-driven continuation with post-quantum authorization-server reissuance (PQ-AS).

\subsection{Experimental Setup}
\label{sec:evaluation-setup}

The cryptographic campaign evaluates \ac{EPA} with \ac{LM-OTS} N24/W4, N24/W8, N32/W4, and N32/W8, alongside reusable FN-DSA-512 (F512) and ML-DSA-65 (M65) continuation baselines.
The configurations use the same root and request-authentication schemes, authorization data, and signed-message structure, isolating the continuation primitive.
Key generation, signing, and verification were measured after warm-up in 30 randomized blocks per operation and configuration.
Complete authorization chains were serialized and verified at depths 0, 1, 2, 4, and 8, and separate depth-one measurements varied the number of provisioned continuation keys up to eight.
The campaign ran on one logical CPU of an Intel i7-12700H under WSL2/Linux.

The first application campaign covers five AI-NativeBench applications: SQLAssistant, BookWriter, RecruitmentAssistant, LandingPageGenerator, and SocialMediaManager.
Each runs under a passive control without the experimental authorization layer, PQ-AS, \ac{EPA} with N24/W4 or N24/W8, and the F512 or M65 reusable-signature baseline.
The workflow evaluation comprises 18 complete randomized measurement blocks across the five applications and six configurations, totaling 540 observations.
The selection and acquisition records are retained in the experimental artifacts.

The second application campaign compares star and two-hop authorization topologies in SQLAssistant.
In both topologies, the application performs three \ac{A2A} handoffs and six business operations, with authorization checks at six designated boundaries.
The difference is who initiates the Compliance Checker handoff and how its authorization is derived.
Each topology uses the same six configurations, with 20 randomized blocks and one excluded warm-up per configuration, yielding 240 measured workflows.

Both application campaigns use the same implementation, corresponding authorization policies and inputs, and deterministic inference replay.
The measured workflow interval includes \ac{A2A} communication, authorization processing, and application execution, but excludes setup and cleanup.
Within-campaign differences are summarized using the mean and descriptive 95\% percentile bootstrap intervals from 10,000 block resamples, without multiplicity adjustment.
Results are not pooled across campaigns: SQLAssistant executes five protected business operations in the first campaign and six in the topology experiment.

Generative AI tools (ChatGPT and OpenAI Codex) assisted with software implementation, testing, and experimental analysis.
The authors reviewed AI-assisted outputs, validated the implementation and reported results through testing and reproducibility checks, and retain responsibility for all research decisions and conclusions.

\subsection{Cryptographic Processing Costs}
\label{sec:evaluation-computation}

Table~\ref{tab:eval-primitives} reports the median cost of continuation-key generation, signing, and verification.
W4 is faster than W8 for both hash-output lengths, while W8 produces smaller signatures by evaluating longer hash chains.
F512 has the lowest verification time but the highest measured key-generation cost under state-specific provisioning.

\begin{table}[htb!]
\centering
\caption{Continuation-primitive costs (ms), median of 30 measurement blocks.}
\label{tab:eval-primitives}
\setlength{\tabcolsep}{5pt}
\begin{tabular}{@{}lrrr@{}}
\toprule
Profile & KeyGen & Sign & Verify \\
\midrule
N24/W4 & 0.101 & 0.035 & 0.035 \\
N24/W8 & 0.536 & 0.234 & 0.274 \\
N32/W4 & 0.107 & 0.037 & 0.040 \\
N32/W8 & 0.609 & 0.292 & 0.331 \\
F512 & 5.018 & 0.301 & 0.027 \\
M65 & 0.145 & 0.197 & 0.078 \\
\bottomrule
\end{tabular}
\end{table}

At eight extensions, median complete-chain verification takes 0.449~ms for N24/W4 and 2.911~ms for N24/W8, compared with 0.517 and 3.211~ms for N32/W4 and N32/W8, 0.540~ms for F512, and 1.645~ms for M65.
Complete-chain verification includes root and continuation signatures and structural checks, but not request-proof verification or policy evaluation.
Primitive timings exclude key reservations and protocol exchanges.

\subsection{Authorization Evidence Size}
\label{sec:evaluation-size}

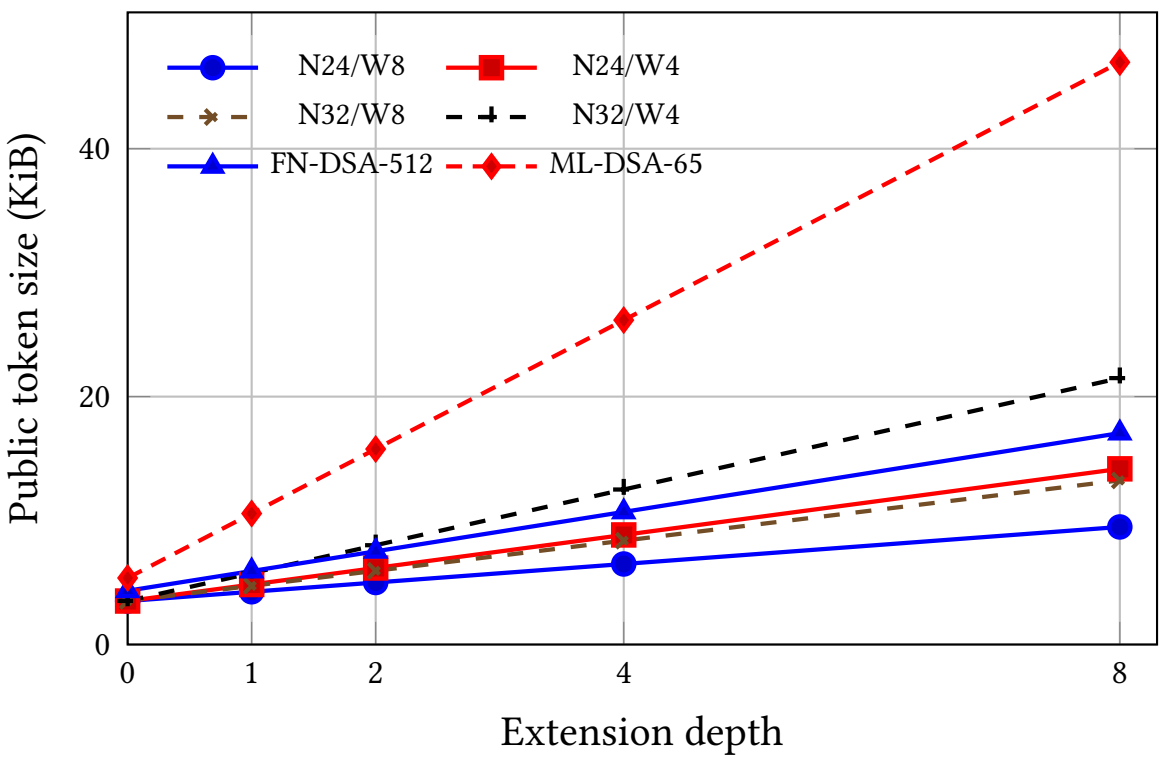
\begin{figure}[htb!]
\centering
\begin{tikzpicture}
\begin{axis}[
    width=0.99\columnwidth,
    height=0.68\columnwidth,
    xmin=0,
    xmax=8.3,
    ymin=0,
    ymax=51,
    xtick={0,1,2,4,8},
    xlabel={Extension depth},
    ylabel={Public token size (KiB)},
    grid=major,
    tick label style={font=\scriptsize},
    label style={font=\small},
    legend style={
        font=\scriptsize,
        draw=none,
        fill=none,
        at={(0.02,0.97)},
        anchor=north west,
        legend columns=2
    }
]
\addplot+[mark=*,thick] coordinates {
    (0,3.509)
    (1,4.256)
    (2,5.003)
    (4,6.497)
    (8,9.485)
};
\addlegendentry{N24/W8}

\addplot+[mark=square*,thick] coordinates {
    (0,3.509)
    (1,4.842)
    (2,6.175)
    (4,8.841)
    (8,14.173)
};
\addlegendentry{N24/W4}

\addplot+[mark=x,thick,dashed] coordinates {
    (0,3.517)
    (1,4.732)
    (2,5.948)
    (4,8.380)
    (8,13.243)
};
\addlegendentry{N32/W8}

\addplot+[mark=+,thick,dashed] coordinates {
    (0,3.517)
    (1,5.764)
    (2,8.011)
    (4,12.505)
    (8,21.493)
};
\addlegendentry{N32/W4}

\addplot+[mark=triangle*,thick] coordinates {
    (0,4.338)
    (1,5.928)
    (2,7.518)
    (4,10.697)
    (8,17.057)
};
\addlegendentry{FN-DSA-512}

\addplot+[mark=diamond*,thick] coordinates {
    (0,5.368)
    (1,10.569)
    (2,15.771)
    (4,26.173)
    (8,46.978)
};
\addlegendentry{ML-DSA-65}
\end{axis}
\end{tikzpicture}
\caption{Public authorization-token size by extension depth, with one provisioned continuation key per state. FN-DSA and ML-DSA are reusable-signature baselines; request proofs are excluded.}
\Description{Token sizes grow with extension depth for four LM-OTS configurations and two reusable-signature baselines.}
\label{fig:eval-size-scaling}
\end{figure}

Figure~\ref{fig:eval-size-scaling} shows public-token growth with extension depth for one continuation key in every state, including the final state.
At eight extensions, N24/W8 produces a 9,713-byte token, compared with 13,561 bytes for N32/W8, 17,466 bytes for F512, and 48,105 bytes for M65.
Under this inline-key representation, N24/W8 is 44.4\% smaller than F512 and 79.8\% smaller than M65; N32/W8 remains 22.4\% smaller than F512.
The configurations compare evidence size under different cryptographic assumptions, not equivalent security levels.

For a fixed authorization payload and one continuation key per state, the public-token size after $d$ extensions is
\[
L(d)=3545+(d+1)P+d(S+65),
\]
where $S$ and $P$ denote the continuation-signature and public-key sizes in bytes.
The average incremental cost is $G(d)=[L(d)-L(0)]/d=S+P+65$ bytes, including 65 bytes of representation overhead.

In the proposed construction, the token size grows linearly with the number of extensions.
Each extension adds 765 bytes for N24/W8, 1,245 for N32/W8, 1,628 for F512, and 5,326 for M65.
Request authentication adds another 5,307 bytes in the evaluated configuration.
The measurements include a continuation public key in the final state, which can be omitted when no further extensions are needed.

Branching capacity also affects size because \ac{EPA} provisions a distinct one-time key for each possible successor, whereas a reusable key can authenticate several successors.
At depth one, capacity for eight successors yields a 10,337-byte N24/W8 presentation with eight keys per state (16 total), compared with 11,377 bytes for F512 and 16,130 bytes for M65 with one reusable key per state (two total).
Unlike the public-token sizes above, these presentations include 5,307 bytes of request-authentication material.
The comparison accounts for successor capacity, but not differences in cryptographic security assumptions or key-custody requirements.

\subsection{Workflow Performance}
\label{sec:evaluation-workflows}

Table~\ref{tab:eval-workflow-latency} reports mean workflow times across the five applications.
All 540 selected measured workflows completed successfully and produced the expected application outputs.

\begin{table}[htb!]
\centering
\caption{Mean workflow execution time (s), with 18 measured repetitions per configuration. PQ-AS+RTT estimates an additional 100-ms round-trip delay per sequential AS token-exchange stage. All other values were measured locally.}
\label{tab:eval-workflow-latency}
\setlength{\tabcolsep}{1.5pt}
\renewcommand{\arraystretch}{1.08}
\begin{tabular}{@{}lccccccc@{}}
\toprule
Application & Passive & PQ-AS & \shortstack{PQ-AS\\+RTT} & N24/W4 & N24/W8 & F512 & M65 \\
\midrule
SQLAssistant & 0.39 & 0.45 & 0.75 & 1.18 & 1.20 & 1.24 & 1.32 \\
BookWriter & 7.04 & 7.15 & 7.45 & 7.75 & 8.04 & 7.95 & 8.10 \\
Recruitment & 6.63 & 6.62 & 6.92 & 7.37 & 7.36 & 7.37 & 7.41 \\
\shortstack[l]{LandingPage\\Generator} & 6.66 & 6.67 & 6.97 & 7.56 & 7.45 & 7.50 & 7.61 \\
\shortstack[l]{SocialMedia\\Manager} & 6.68 & 6.77 & 7.07 & 7.33 & 7.39 & 7.25 & 7.54 \\
\bottomrule
\end{tabular}
\end{table}

Across the five applications, paired mean differences relative to local PQ-AS ranged from 568 to 890 ms for W4 and from 628 to 892 ms for W8, with all descriptive 95\% bootstrap intervals excluding zero.
In contrast, paired W4--W8 intervals included zero in four of the five applications, providing no consistent workflow-level ranking between these profiles.

To examine the effect of AS placement, Table~\ref{tab:eval-workflow-latency} estimates PQ-AS latency with an additional 100-ms round-trip delay per sequential token exchange.
This value represents an illustrative cross-region deployment scenario, consistent with published cloud network latency measurements~\cite{ibm-cloud-latency:2026}.
All five workflows have three sequential exchange stages, although BookWriter performs two of its four exchanges concurrently.
The estimate assumes unchanged processing costs and excludes additional connection setup and other network effects.
PQ-AS remains faster under this scenario, but its advantage decreases as AS communication latency increases.

\subsection{Multi-Hop Authorization}
\label{sec:evaluation-multihop}

In SQLAssistant, Compliance Checker receives authorization from the orchestrator (star) or SQL Generation (two-hop).
Both topologies perform the same business operations, and all 240 measured workflows completed with matching outputs.

\begin{table}[htb!]
\centering
\caption{SQLAssistant workflow latency under two authorization topologies (20 repetitions per configuration). $\Delta$ is two-hop minus star, with descriptive 95\% bootstrap intervals.}
\label{tab:eval-multihop-latency}
\setlength{\tabcolsep}{3pt}
\renewcommand{\arraystretch}{1.05}
\begin{tabular}{@{}lrrl@{}}
\toprule
Profile & Star (s) & Two-hop (s) & $\Delta$ ms [95\% CI] \\
\midrule
Passive & 0.369 & 0.374 & $+5$ [$-3$, 14] \\
PQ-AS & 0.456 & 0.454 & $-1$ [$-11$, 11] \\
N24/W4 & 1.209 & 1.260 & $+50$ [35, 66] \\
N24/W8 & 1.233 & 1.293 & $+60$ [37, 84] \\
F512 & 1.235 & 1.281 & $+46$ [31, 61] \\
M65 & 1.354 & 1.443 & $+88$ [75, 104] \\
\bottomrule
\end{tabular}
\end{table}

As shown in Table~\ref{tab:eval-multihop-latency}, two-hop increased mean execution time by 50--60 ms for EPA and 46--88 ms for the reusable baselines.
Passive and PQ-AS differences were small relative to their intervals, and PQ-AS remained faster than the continuation-based configurations.
Because the \ac{A2A} caller also changes, these differences do not isolate the cost of an additional authorization extension.

The token-size comparison uses eight continuation keys in the root state and one in each subsequent state.
For the reusable baselines, however, a single root key can authenticate all eight successors.
Table~\ref{tab:eval-multihop-size} therefore also reports calculated token sizes with one root key instead of eight.

\begin{table}[htb!]
\centering
\caption{Final authorization-token sizes (bytes) in SQLAssistant.
Rows marked $^\dagger$ are calculated single-root-key alternatives.}
\label{tab:eval-multihop-size}
\setlength{\tabcolsep}{5pt}
\renewcommand{\arraystretch}{1.05}
\begin{tabular}{@{}lrrr@{}}
\toprule
Profile & Star & Two-hop & Growth \\
\midrule
PQ-AS (JWT) & 5,303 & 5,305 & 0.0\% \\
N24/W4 & 6,503 & 8,405 & 29.2\% \\
N24/W8 & 5,903 & 7,205 & 22.1\% \\
\midrule
F512 (8 root) & 13,558 & 15,723 & 16.0\% \\
F512 (1 root)$^\dagger$ & 7,279 & 9,444 & 29.7\% \\
M65 (8 root) & 25,696 & 31,559 & 22.8\% \\
M65 (1 root)$^\dagger$ & 12,032 & 17,895 & 48.7\% \\
\bottomrule
\end{tabular}
\end{table}

N24/W8 remains smaller than both reusable baselines under the calculated single-root-key configurations.
PQ-AS produces smaller tokens but does not preserve the same holder-authenticated authorization lineage.

\subsection{Measurement Scope and Limitations}
\label{sec:evaluation-limitations}

The application experiments use deterministic inference replay, local services, and single-host key custody.
In the SQLAssistant star workflow, three handoffs averaged 498 ms of the 1.209-s N24/W4 execution, while five verification calls totaled 24.8 ms, including 2.4 ms for native lineage verification.
These intervals overlap, and communication, runtime initialization, IPC, storage, and policy costs were not isolated.
The workflow differences therefore reflect the evaluated implementations rather than extension costs alone.

The 100-ms RTT adjustment illustrates the effect of additional network latency but was not measured in a remote deployment.
Distributed key custody and performance comparisons at equivalent cryptographic security levels remain outside the evaluated scope.

\section{Discussion}
\label{sec:discussion}

The results reveal trade-offs among authorization evidence, runtime costs, and key-management requirements.
These differences must be considered alongside the measured costs.

\subsection{Cryptographic and Representation Trade-offs}
\label{sec:discussion-tradeoff}

Under the evaluated inline-key representation, N24/W8 produces the smallest tokens, while W4 offers faster verification for both hash-output lengths.
The advantage over F512 partly reflects public-key size: although F512 signatures are smaller than N24/W4 signatures, its larger public keys increase accumulated evidence.
Referencing reusable public keys rather than including them in every state could change this comparison.

Unlike reusable signatures, \ac{LM-OTS} requires a separate key for each potential successor.
The single-root-key calculations in Table~5 narrow, but do not eliminate, the N24/W8 size advantage in the evaluated topologies.
These comparisons do not establish equivalent cryptographic security or key-compromise properties.

\subsection{Architectural and Security Implications}
\label{sec:discussion-boundaries}

\ac{EPA} and PQ-AS both support offline verification of presented authorizations, but differ in their evidence and operational dependencies.
EPA preserves holder-authenticated transitions from the issuer-signed root and supports local extension, whereas PQ-AS requires online reissuance and separate records to reconstruct earlier transfers.
The latter can apply current server policies at each reissuance, while local extension depends on continuation-key custody and policy enforcement by protected services.
Neither approach guarantees authorization attenuation through cryptographic authenticity alone.

In the evaluated workflows, PQ-AS achieved lower mean latency with a local authorization server.
An illustrative 100-ms RTT adjustment narrowed but did not reverse this advantage.
However, differences in runtime architecture, key provisioning, and policy enforcement prevent isolating extension costs or establishing a general performance ranking.
The evaluated single-host custody also requires exclusive key ownership or durable coordination to prevent key reuse across replicas, which remains unevaluated.

\section{Conclusion}

This paper presented \ac{EPA}, a post-quantum extensible authorization construction that separates reusable request authentication from one-time \ac{LM-OTS} continuation keys.
The construction supports local authorization extensions while preserving public, offline verification of the accumulated authorization lineage.
We evaluated its implementation in five \ac{A2A} applications, including a two-hop authorization workflow.
At eight extensions, N24/W8 reduced public-token size by 79.8\% relative to the evaluated ML-DSA-65 representation, while PQ-AS achieved lower mean workflow latency with a local authorization server.

These results expose a trade-off between retaining authorization history within the token and relying on reissuance by the \ac{AS}, with different costs for evidence size, handoffs, and key custody.
More broadly, post-quantum migration of extensible authorization cannot be assessed by signature size alone: how authorization evidence accumulates, how it is verified, and who controls the keys are equally important design choices.

\bibliographystyle{ACM-Reference-Format}
\bibliography{references}

\appendix

\section{Continuation-Authenticity Experiment and Proof}
\label{app:security-proof}

This appendix formalizes the continuation-authenticity experiment and proves the proposition in Section~\ref{sec:security-target}, using the states, encodings, and commitments defined in Section~\ref{sec:EPA-representation}.

\subsection{Protected Instances and Oracle Queries}

The experiment fixes a trusted issuer verification key and gives a quantum polynomial-time adversary access to classical signing interfaces.
An honest provisioning interface $\mathsf{NewProtectedKey}$ independently generates standalone \ac{LM-OTS} key pairs, each with a uniformly sampled 128-bit identifier $I$ and $q=0$, and returns the public key.
The adversary may request up to $N$ protected instances adaptively, reference their public keys in candidate continuation-key sets, and generate arbitrary other keys.
Protected private keys remain secret, and adaptive compromise after provisioning is excluded.
A protected instance is identified by its complete public key, and all references to it share one lifetime signing allowance.

A verified lineage $\mathcal L_i$ includes its signed root, successor states, selected key indices, and signatures.
Its signature-free prefix is
\[
X_i=(pk_{\mathrm{AS}},R,(c_1,S_1),\ldots,(c_i,S_i)),
\]
with $\mathsf{LC}(X_i)=\ell_i$.
Signatures are verified as part of $\mathcal L_i$ but omitted from $X_i$.

Let $Q_{\mathrm{AS}}$ record the canonical root messages signed by the issuer oracle, and let $Q_k$ record contextual continuation queries that produced a signature under protected key $k$.
For a query $(\mathcal{L}_{i-1},c_i,S_i)$, the continuation oracle verifies the predecessor lineage under the trusted issuer key, reconstructs $\ell_{i-1}$, and selects $K_{i-1}[c_i]$.
The adversary may invoke the oracle for any selected protected key, without proving custody.
This models a stronger adversary than the operational interface, which also checks key custody.
The oracle accepts no caller-supplied commitment and permits at most one signing attempt per protected key across all states.
If signing produces a signature, the interface records $(X_{i-1},c_i,S_i)$ in $Q_k$, whether or not delivery succeeds.
An attempt failing without a signature still consumes the key but contributes no query to $Q_k$.
The experiment exposes no partial signing secrets from failed attempts.
Successor authorization data may be chosen arbitrarily; the experiment imposes no application-specific attenuation checks.
The adversary succeeds if a lineage accepted by $\mathsf{VerifyLineage}$ contains a root absent from $Q_{\mathrm{AS}}$ or a transition under a protected key $k$ without a corresponding contextual query in $Q_k$.
The same test applies to verified predecessor lineages submitted in signing queries.
A different valid signature for an already authenticated contextual transition does not constitute success.

\subsection{Proof of Prefix Binding}

The root commitment hashes a domain tag, issuer key, profile descriptor, and initial state; each continuation commitment hashes a distinct tag, profile descriptor, predecessor commitment, selected key index, and successor state.
By canonical, injective serialization, these fields have unambiguous representations.

Suppose distinct signature-free prefixes $X_i$ and $X'_j$ produce the same commitment.
If their final serialized hash inputs differ, they give a collision in $H_{\mathrm{lin}}$.
If the inputs agree, injectivity identifies their domain tags and fields.
The distinct root and continuation tags exclude equality between those two types of inputs.
For two roots, equal inputs identify the same issuer key, profile, and initial state.
For two continuations, equal inputs identify the same profile, key index, and successor state, and equal predecessor commitments.
Repeating the argument for the predecessor prefixes produces either a collision or identical roots and extensions, contradicting the assumed distinctness.
Thus, distinct prefixes with equal commitments imply a collision in $H_{\mathrm{lin}}$.
Because the prefixes exclude signatures, alternative signatures on the same authenticated transition do not affect this result.

\subsection{Reduction for Continuation Authenticity}

Condition first on distinct identifiers among protected instances.
Independently sampled 128-bit identifiers collide with probability at most
\[
\binom{N}{2}2^{-128}=\frac{N(N-1)}{2^{129}}.
\]
The assumed multi-instance \ac{LM-OTS} experiment supplies up to $N$ protected public keys, including adaptively provisioned instances, and permits at most one classical chosen-message signing response per key.
Adversarially generated auxiliary keys may reuse identifiers, but the forgery condition concerns signatures under complete protected public keys.

Three reductions simulate the adversary's environment.
The issuer-forgery reduction uses its issuer signing oracle and generates continuation keys locally.
The continuation-forgery reduction uses the multi-instance \ac{LM-OTS} provisioning and signing oracles while generating the issuer key locally.
The collision-finding reduction generates both types of signing keys locally and evaluates the given lineage hash function.
Each reduction maintains the signing records and applies the same lineage-verification and key-selection checks as the experiment.

The reductions inspect the adversary's final lineage and each verified predecessor submitted during signing queries.
They identify the first accepted root or protected transition without a corresponding signing record, including violations encountered before a subsequent honest signing response.
This prevents an earlier forged transition from being treated as authenticated merely because a later successor was legitimately signed.

An accepted root message absent from $Q_{\mathrm{AS}}$ yields an issuer EUF-CMA forgery.
Otherwise, consider an accepted transition under protected key $k$ whose contextual query $(X_{i-1},c_i,S_i)$ is absent from $Q_k$.
Let $m_i$ denote the canonical continuation message defined by the authenticated predecessor commitment, profile, selected key index, and successor state.
If $m_i$ was never signed under $k$, its accepted signature yields a one-time signature forgery.
Otherwise, the same message was signed for a different contextual transition.
Injectivity of the continuation encoding implies that these transitions have the same profile, key index, successor state, and predecessor commitment.
Since their contextual transitions differ, their predecessor prefixes are distinct despite having the same commitment, yielding a collision in $H_{\mathrm{lin}}$ by prefix binding.
These cases cover every successful authenticity attack outside the identifier-collision event.
Multiple references to the same protected key preserve its single signing allowance.
A union bound gives the proposition in Section~\ref{sec:security-target}, with the reductions' costs included in their primitive advantages.

\end{document}